\documentclass[11pt,a4paper]{article}
\usepackage[margin=26mm]{geometry}
\usepackage{fontspec}
\usepackage[british]{babel}
\usepackage{graphicx}
\usepackage[hidelinks]{hyperref}
\title{Kim Rose: The Failure of a Promising Scientific Career}
\author{G. Dautcourt}
\date{}
\begin{document}
\maketitle
\begin{abstract}

Dr Kim Rose was the highly gifted son of a British citizen who was fully integrated into the ‘German Democratic Republic’. He had every prospect of a promising scientific career. Why did he fail in the GDR?

Insulating science from so-called ‘Western influences’ was one way in which the ruling party maintained its grip on power. A sharp observer, Dr Rose could see beyond the ‘stifling bell jar of GDR science’, as the prominent East German physicist Robert Rompe once described the situation in his own field. Dr Rose recognised that the findings of many of his colleagues were of no significance internationally. They thanked him by dismissing him without notice. His attachment to his family kept him in the GDR. Unhappy circumstances led to ‘an inexorable slide into wretchedness’ \cite{ref1}. He died alone at only forty-eight.

The author seeks to trace Dr Rose’s scientific career in the context of the history of astrophysics in the GDR.

\end{abstract}

\section{The Rose Family}

The family history of the British anthropologist Fred Rose, Kim Rose’s father, who was known for his work on the lives of Aboriginal Australians, is a fascinating account of human lives during the Cold War, shaped decisively by the events of the time. The Australian historians Peter Monteath and Valerie Munt told the story with great sympathy in their book \textit{Red Professor: The} \textit{Cold War Life of Fred Rose}, published in 2015 \cite{ref1}.

\begin{figure}[htbp]
\centering
\includegraphics[height=68mm]{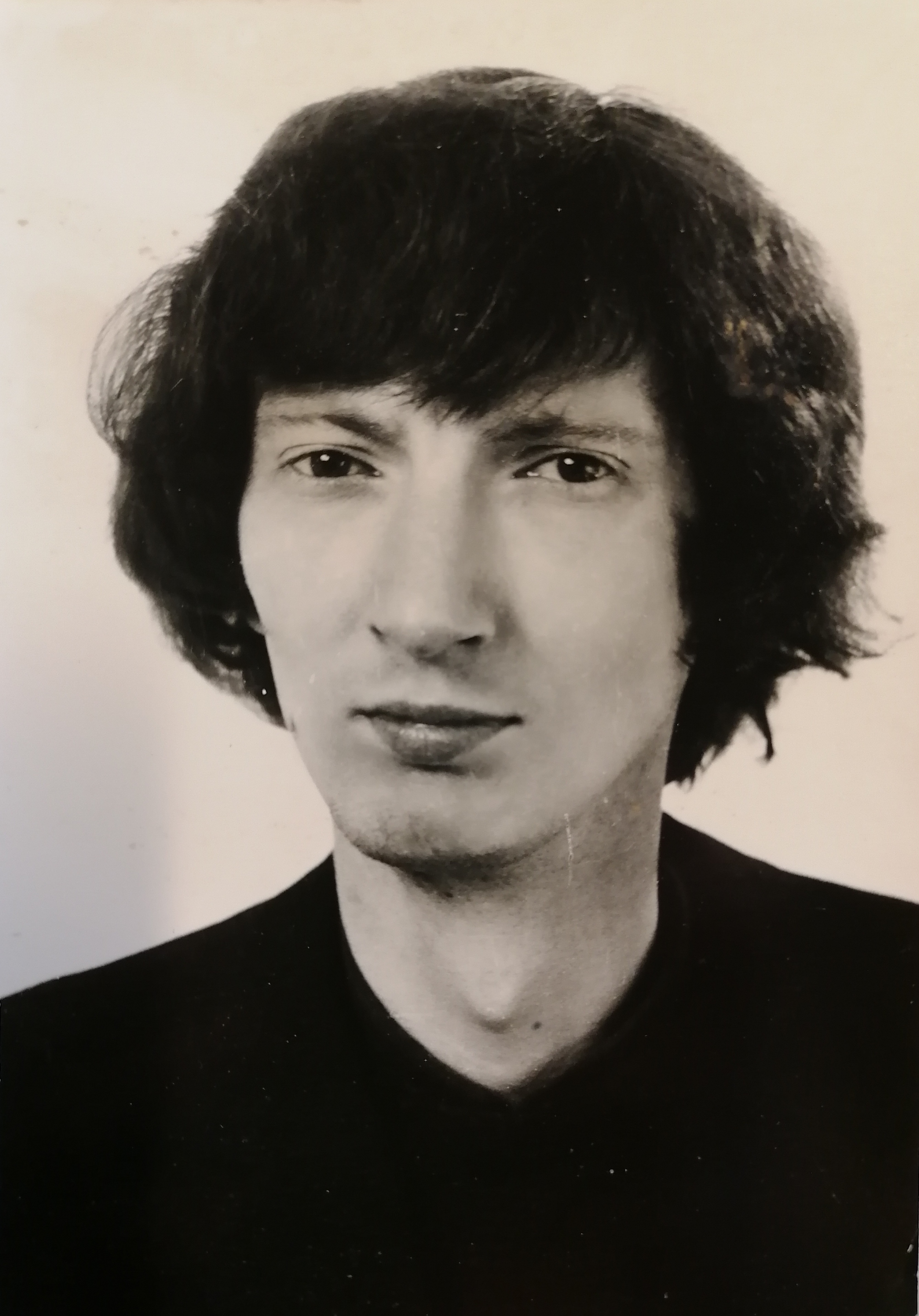}
\caption{Dr Kim Rose}
\end{figure}

Fred Rose was born in London in 1915, studied anthropology at Cambridge and went to Australia in 1937. A government post as a meteorologist in northern Australia seemed to him the best way to pursue his interest in Aboriginal Australians. The government had established reserves for Aboriginal people there. Fred Rose had met his German wife, Edith Linde, in England. She was a daughter of Richard Linde, an anti-fascist patent attorney from Hohen Neuendorf near Berlin. Edith Linde followed Fred Rose to Australia, where they married in 1939. Their first son, Kim Rose, was born on 17 January 1941.

During the Second World War Fred and Edith Rose joined the Communist Party of Australia and became active members, Fred especially. The family remained in Australia after the war, although life there grew steadily more difficult. Only in 1953 did Edith Rose return to her Berlin family with the three daughters born in the meantime, while her husband initially stayed in Australia with their son Kim. By then his scholarly publications on Aboriginal Australians had made him known in his field. In 1954 Fred Rose became embroiled in the so-called Petrov Affair, the most spectacular espionage case in Australian history. He was accused of assisting Soviet espionage and summoned as a witness before the Royal Commission.

There was no prospect of a university post in anthropology in Australia. In 1956 he too returned to Europe with Kim. In Berlin, his father-in-law Richard Linde had for some time been trying to secure him a post at Humboldt University. Fred Rose was initially appointed lecturer in anthropology and rose to the rank of full professor at Humboldt University by 1969. 

The GDR Ministry for State Security was also interested in Fred Rose. Given his position as a British citizen tolerated in the GDR, he had no qualms about working closely with the Ministry. Edith Rose, a Communist herself, also worked for a time as a so-called ‘unofficial collaborator’ for the Ministry, known in GDR parlance simply as the ‘Stasi’. The Roses felt they owed the GDR a debt of gratitude for their integration into the East German state and for the privileged position they enjoyed in its society.

It was hard for them and their children to find their feet in this unfamiliar and rather closed society. The children had grown up speaking English in the free atmosphere of Canberra and had first to learn German. Kim, who arrived in the GDR at fifteen, in particular is likely to have had difficulty understanding the East German mentality.

After finishing secondary school, Kim studied physics at Humboldt University. He completed his studies in 1965 and took up a postgraduate research studentship at the Academy of Sciences in September. The influential physicist Robert Rompe probably pointed Kim in that direction. At the Academy’s Institute of Pure Mathematics there was a research group led by Professor Hans-Jürgen Treder, which worked on problems in general relativity and enjoyed Rompe’s strong patronage.

\section{Gravitational Theory in East Berlin}

There were historical reasons why research on Einstein’s theory of gravitation was housed in an institute of mathematics. Einstein’s expulsion from Germany in 1933 and the discrimination against his theories under the Nazi regime had left gaps in the research. After the Second World War, prominent members of the Academy sought to carry on Einstein’s work in Berlin, where it had originated. From November 1946 the Academy’s director was the mathematician Josef Naas, a survivor of the Nazi concentration camp at Mauthausen. In 1952 he brought the Greek physicist Achilles Papapetrou from Manchester to his Academy institute for mathematics in East Berlin. Between 1952 and 1961 Papapetrou did much to enrich research in theoretical physics in the GDR. In 1961, however, as the Cold War intensified and the building of the Berlin Wall isolated East German science, he decided to go to Paris. His pupil Hans-Jürgen Treder took over the group he had founded. The author of this article was also a member of that group.

Treder had risen quickly. His political background played a substantial part in that. He had joined the Communist Party in West Berlin as early as 1945 and was a founding member of the Free German Youth in Berlin-Charlottenburg. He therefore knew personally the circle around Erich Honecker on its Central Council, the future East German leader. This later made him untouchable. Papapetrou’s support soon made him known internationally as well. With the help of uncritical patrons such as the physicist Rompe, who held senior posts at the Academy, he quickly became a professor and was elected to the Academy as early as 1966.

Meanwhile, the ‘golden age’ of gravitational theory and relativistic astrophysics had begun. Quasars had been discovered in 1963 and the cosmic microwave background in 1965. Pulsars followed in 1967. To all appearances, gravitational theory in its full non-linear form held the key to understanding all these discoveries.

Treder’s group benefited from these rapid international developments. In October 1966 it was given a well-equipped institute of its own in the former Berlin University Observatory in Potsdam-Babelsberg. It henceforth went by the pompous name of the ‘Institute for Relativistic and Extragalactic Research’. The astronomers already there had to retrain in ‘extragalactic astronomy’, with the 2-metre Schmidt telescope at Tautenburg Observatory as their observing facility. The GDR’s professors of astronomy were appalled that someone who knew nothing about astronomy could become director of an observatory with such a long tradition.

\section{The Babelsberg Habitat}

For Treder’s staff who lived in Berlin, including Kim Rose, the change of workplace brought problems. Since the building of the Wall around West Berlin, getting to the new site south-west of Berlin had become considerably harder. Depending on where one lived in East Berlin, the journey could take two to three hours each way, involving trams, suburban trains, buses and the regular Deutsche Reichsbahn rail service. The ‘Berliners’ were therefore required to be in Babelsberg on only one working day a week. None of this affected the boss. He lived comfortably in the director’s house on the extensive, park-like grounds of Babelsberg Observatory. As a full member of the Academy he also had a car and driver at his disposal at all times.

The Berliners had to put up with the inconvenience. Far more worrying was the failure to meet the actual research objectives. With gravitational theorists and astronomers under one roof, the institute might have played an important part in current research. Yet the lack of international contacts and the director’s overestimation of his own abilities left no incentive to do so. The group transferred to Babelsberg worked mainly on dubious theories of gravitation in the Treder mould and had no links with other groups, whether in other socialist countries or in the West. Even within the institute there was no contact with our colleagues in astronomy.

The author of this article, himself an astrophysicist by training, had criticised the direction of the research early on and was consequently removed from his post as head of the Theory Department in Babelsberg.

The following episode says something about the institute’s international standing. The Soviet physicist and gravitational theorist E. M. Lifshitz came to East Berlin in April 1967 for talks with Akademie-Verlag. The subject was the German edition of the world-famous ‘Landau–Lifshitz’ series of textbooks, written jointly with Lev Landau. On that occasion he also spoke with me, his translator. Lifshitz saw no need to visit Treder and made fun of the institute’s long-winded name.

Another incident ought to have given the Academy’s leadership pause. At the end of August 1967 the XIII General Assembly of the International Astronomical Union (IAU) took place in Prague, the Czech capital. The GDR’s National Committee for Astronomy moved to establish a new IAU commission on ‘Relativistic Astrophysics and Cosmology’. Treder was behind the proposal and presumably hoped to become president of the commission himself. Yet he did not even come to Prague to make the case for it. The proposal was rejected. The need for such a commission had long been apparent. It came into being at the XIV IAU General Assembly in Brighton in 1970, but with a Soviet president, Yakov Zel’dovich.

Meanwhile, Treder’s star, visible only in the GDR, continued to rise. In 1967 a major reform of the Academy began, driven by its secretary-general, E. A. Lauter.\footnote{The historian Reinhard Buthmann describes Lauter’s rise and fall in detail in his extensive work \textit{Versagtes Vertrauen} \cite{ref4}.} In the course of the reform, Babelsberg Observatory became part of a ‘Central Institute for Astrophysics’ (ZIAP), with Treder as director. This gave him control of all astronomical research conducted by the Academy. The following year Treder went on to head the overarching research division ‘Cosmic Physics’, which included all the geophysical institutes alongside the astronomical establishments. As a result of the reform, the Potsdam establishments of the ZIAP were organised into two divisions. Division I comprised Babelsberg Observatory. Division II included parts of the former Institute for Stellar Physics on Potsdam’s Telegraphenberg and staff from Steenbeck’s disbanded Institute for Magnetohydrodynamics in Jena. There was also a cross-divisional Theoretical Astrophysics Department with staff on the Telegraphenberg and in Babelsberg.\footnote{Günther Rüdiger has given a lively and readable account of the history of astrophysics in Potsdam \cite{ref5}. My colleague Klaus Fritze recounted his experiences at Babelsberg Observatory in a richly illustrated booklet \cite{ref6}.}

\section{A New Babelsberg Research Group}

Would the restructuring improve the direction of the research? Early in 1969, in an unpublished memorandum entitled ‘Prospects for Relativistic Astrophysics in the GDR’, I made a number of proposals and set out the reasons for them as follows:

\begin{quote}

Relativistic astrophysics is the youngest, most topical and most promising branch of astrophysics. This is evident in the interest it arouses among astronomers and astrophysicists as well as among gravitational theorists, plasma physicists and nuclear physicists, and in the disproportionately rapid growth in the number of publications, summer schools and conferences in recent years … The reason for this international activity probably lies in the fact that the observations in question (quasi-stellar objects, radio galaxies, variable galaxies, supernovae, X-ray sources, pulsars, the electromagnetic background radiation at all frequencies, especially the 3 K microwave background, cosmic rays and so on) point to states of cosmic matter that in many cases appear to be beyond the reach of existing physical models. They often involve extremely large energy transfers and in a number of cases suggest the existence of strong gravitational fields that must be described by Einstein’s theory of gravitation. Astrophysical research in the GDR that fails to integrate theoretical work in relativistic astrophysics has no future and would cut itself off from the leading research in the world. The importance of this line of research was recognised early in the Soviet Union. The schools of Ginzburg, Zel’dovich and Shklovsky make a substantial contribution to international research, particularly in theory. The undersigned’s contacts with Soviet colleagues to date have shown that collaboration is possible and that the Soviet side wants it too.

\end{quote}

This memorandum may have helped to secure me a small group of three researchers in the course of the Academy reform. It would surely have been hard to understand if I had been left to work in isolation, when up to then Treder and I had been the only scientists with a habilitation. The group was housed in the cross-divisional department and formed its Babelsberg contingent. Gerhard Ruben became head of the department. He was also Treder’s deputy at the ZIAP and often its acting director.

Since he too had an influence on Kim Rose’s life, we should say something about him and his background.

Gerhard Ruben was the son of the German Indologist Walter Ruben (1899–1982). Walter Ruben had been a \textit{Privatdozent} in Indian philology in Frankfurt am Main since 1931. In 1935 he took up a three-year professorship in Indology at the University of Ankara in Turkey. He stayed on in Turkey with his family as a political émigré. He and his wife were classed as half-Jewish. After the war he wanted to return to the GDR, but was unable to do so straight away. He first accepted a professorship in Chile. Only in 1950 could he move to the GDR, where as a ‘Western émigré’ he had certain difficulties to contend with. His scholarly expertise, however, was undisputed. He was given a professorship in Indian studies at Humboldt University in Berlin, and as director of the Institute of Oriental Studies he also held a senior position in the Academy of Sciences. His son Gerhard Ruben studied astronomy in Berlin and Potsdam. In 1959 he was sent to the Soviet Union and returned to the Astrophysical Observatory Potsdam in 1962 after three years of postgraduate research in Moscow. As secretary of the observatory’s very small Socialist Unity Party (SED) group and an eager ‘unofficial collaborator’ (IM) of State Security, he played an important part in the various metamorphoses that Potsdam astrophysics had to endure.

\section{Kim’s Productive Years}

Kim Rose was a member of my research group from its foundation in September 1969.

His research studentship had been extended the previous year, but he had now finished his thesis, ‘On the Influence of Irreversible Processes in a Gravitating Relativistic Gas’.

Treder’s initial assessment of Kim Rose’s scientific abilities was favourable. In a report to the Ministry for State Security dated 24 April 1966, he wrote of Kim \cite{ref7}:

\begin{quote}

… He works in relativistic astrophysics, especially extragalactic astronomy. The subject of his thesis is Statistical Thermodynamics in Strong Gravitational Fields … He has excellent scientific ideas and could become a very good physicist if he develops better discipline. He lets anything that does not interest him slide, and so comes across as sluggish and ponderous. This can also be seen in his outward appearance. In some respects he is comparable to the beatniks. The secret informant cannot offer a political assessment …

\end{quote}

Treder himself was a GI, a ‘secret informant’ for the Stasi, under the code name ‘Forscher’.

It is hardly surprising that the Stasi asked Treder to report on Kim. State Security had extensive information on Kim’s parents and knew all about his Australian background and the surveillance he had been under by the Australian intelligence service ASIO. Once Kim’s parents had been recruited as informants, every effort was made to enlist Kim himself in the service of the Stasi. In Kim’s circle in Berlin-Pankow there was lively discussion of the suppression of the Czechoslovak reform movement under Dubček by Warsaw Pact troops in August 1968. As throughout the GDR, sympathies lay with the Prague Spring. A Stasi informer among Kim’s friends had reported the conversations. But Kim refused to spy as well. As a foreigner, he said, he understood perfectly well that the GDR had to defend itself against its enemies, but the Stasi could surely find better and more promising sources than him. These were the arguments he put to the Stasi officers as they continued to press him. The idea of spying on his friends was unbearable to him. As the historians Monteath and Munt recount in \textit{Red Professor}, the years of trying to recruit Kim for the Stasi came to nothing. In 1973 the Stasi gave up and classified Kim as an ‘archived person’, of no further interest to them.

In my research group Kim Rose had little interest in pursuing his previous subject. Instead he accepted the suggestion that he take a closer look at spatially homogeneous, anisotropic cosmological models.

Mathematically, such cosmological models are defined by the existence of a Lie group with at least three parameters and spacelike generators. The first task was to find the corresponding cosmological solutions of Einstein’s field equations for all the Lie groups. The next was to determine the behaviour of the cosmic microwave background in these models, taking account of the isotropising effect of electron scattering. What was new in our treatment was that we included the polarisation of the radiation.

Kim’s subject was very much of the moment. In England, for example, G. F. R. Ellis and M. A. H. MacCallum were advancing the theoretical work. I corresponded with R. B. Partridge at Princeton University. He and Wilkinson were measuring the anisotropy of the cosmic microwave background there. In February 1970 he wrote to tell me that Wilkinson had obtained upper limits on its polarisation. For the first time we had a chance to compare our results with observations.

We also had to use numerical methods in our calculations. Babelsberg Observatory had a computing centre, but the computers available there were domestically produced and far too slow for our purposes. Dresden, on the other hand, had the fastest computer then available in the GDR, an Elliott 503. It had come from England and been left over from a Leipzig trade fair. Compared with what came later, using it could hardly have been more awkward. Programs written in ALGOL were punched onto paper tape. Correcting errors was immensely laborious. You stood at the console yourself and fed the reels of punched tape in by hand. Other departments of the ZIAP made heavy use of the Elliott too. I remember many a trip to Dresden with Kim.

It was a disadvantage for the group that Kim Rose and I lived in Berlin and worked from home. My other colleagues worked in Babelsberg. They were Klaus Fritze, a long-serving Babelsberg astronomer, and Ulrich Dyllong, who had come from Jena after completing his studies in physics. We met at the observatory once a week.

For GDR scientists, contact with colleagues in the West was generally possible only by letter, and the management inspected the correspondence. Permission to attend conferences was rarely granted and in later years was reserved for a select circle of politically reliable ‘travel cadres’. All contacts were monitored by State Security. Early in 1970 A. Mercier invited me to a symposium on cosmology in Gwatt, Switzerland, and offered to cover my travel and accommodation expenses. When the Academy refused me permission, I asked Mercier to invite Kim Rose in my place on the same terms. Treder, who was going to Gwatt himself, authorised the trip. As a British citizen, Kim had no trouble going.

Exchange visits with colleagues in the Eastern Bloc, on the other hand, were possible. In the summer of 1970 a much more extensive collaboration with the Soviet Union seemed to be taking shape. The leadership of the GDR Academy wanted to reach formal agreements with institutes of the Soviet Academy of Sciences and with the ‘Astro-Soviet’, which co-ordinated astronomical research in the Soviet Union. The plan was to agree on a joint programme of work for an initial period of two years. Experts from the ZIAP, myself among them, discussed the details in Moscow. The GDR side had brought a Treder-inspired proposal for the theoretical research programme, in which only Treder’s group was represented. The discussions ended with my colleagues at the head of the agreement that was adopted. The talks given by Treder’s pupils in Moscow had met with little interest from the Soviet partners. In the face of fierce opposition from Ruben, Zel’dovich insisted that both he, on behalf of the Soviet side, and I, as the person responsible on the GDR side, sign the part of the agreement that concerned our work.

Implementing the research programme was a different matter. In our field, Zel’dovich’s group was regarded as the most successful team in the world. Leading international scientists such as Kip Thorne and Stephen Hawking made repeated visits to Moscow. It was clear that our small group still had a great deal of work to do to reach the level of our partners.

The agreement with Zel’dovich provided for several exchange visits of a few weeks each. Zel’dovich took up the opportunity at the beginning of November 1970, joining our Babelsberg group with his closest collaborator, Igor Novikov. During this visit they saw where power here really lay. Treder and his paladins called the tune. At most, Ruben, Treder’s dependent follower, still had a certain influence. Ruben had probably not forgotten his defeat in Moscow. He blocked my repeated applications for a return visit. Instead, he offered to see if ‘two or three days could be added’ to a Moscow seminar on cosmic rays in July 1971 that I was due to attend, so that the work arising from the collaboration plan could ‘be dealt with at the same time’.

My part in reaching an agreement with the Soviet Academy had probably also been noticed by E. A. Lauter, the Academy’s secretary-general, who was responsible for foreign contacts. In any event, I was given the opportunity to attend the Sixth International Conference on Gravitation in Copenhagen in July 1970. I tried to obtain an invitation for Kim as well, but attendance was limited to 200. Treder could not attend for health reasons, though he was indirectly involved as a member of the international committee for gravitation and general relativity that organised the conference. Representatives of relativistic astrophysics, which had grown rapidly in recent years, demanded a say in the committee’s decisions. In the end the gravitation committee had to agree to change its membership. A number of members, including Treder, were selected by lot to step down, and the participants at the conference elected new members, including my old teacher Papapetrou, Igor Novikov and myself.

Inevitably, there were also fierce political clashes. The Soviet delegation in Copenhagen, at about sixteen people, was one of the largest allowed to travel to a scientific conference in the West. The quarrel began with the charge that Israeli scientists had been unable to attend the previous gravitation conference, held in 1968 in Tbilisi in the Soviet Union. A Western scientist demanded an apology from the Soviet delegates. The outgoing committee had also decided that the next gravitation conference should take place in Israel. The head of the Soviet delegation, Dmitri Ivanenko, vehemently opposed this. The Copenhagen meeting was probably the most dramatic point at which the Cold War impinged on our field.\footnote{The Italian historian Roberto Lalli has produced a comprehensive account of these events through meticulous research \cite{ref8}.}

\section{The End of the Research Group and the Consequences for Kim}

What was regarded internationally as recognition of scientific achievement had the opposite effect in the GDR. After returning from the conference I was subjected to disciplinary proceedings and forced to give up my work on the gravitation committee. My research group was disbanded in November 1971.\footnote{The German historian Reinhard Buthmann was able to reconstruct the events accurately from the surviving Stasi records alone, without any prior knowledge of me \cite{ref9}. See also \cite{ref4}.}

Kim received the following telegram from Treder’s secretary:

\begin{quote}

Essential that you see Prof Treder in Babelsberg for a discussion on Friday 12 November 1971, 10.35 to 10.55. Wever.

\end{quote}

Treder assigned him a new topic, ‘about three weeks of work’. Much the same happened to the rest of my staff. They were all forbidden to work with me.

Until then the work with Kim had been very successful. At the request of the institute’s management I submitted the following assessment of him:

\begin{quote}

Mr Kim Rose, who holds a diploma in physics, is a British citizen and lives with his family in the GDR. He completed his studies in physics at Humboldt University in Berlin in 1965 and in the autumn of 1965 took up a postgraduate research studentship at the Institute of Pure Mathematics of the German Academy of Sciences (DAW) in Berlin-Adlershof. The studentship was due to run until September 1968. It was extended to the end of August 1969 and concluded on schedule with the completion of his doctoral thesis. On 1 September 1969 he was appointed research assistant at the Institute for Relativistic and Extragalactic Research, which subsequently became part of the Central Institute for Astrophysics. Since then, under Dr Dautcourt’s supervision in the Department of Relativistic Astrophysics, Mr Rose has worked on the range of problems posed by spatially homogeneous, anisotropic cosmological models. These include deriving the field equations for all Bianchi types, seeking suitable means of solving those equations, particularly by numerical methods, developing the theory of radiative transfer in these models (including polarisation), and investigating the propagation of the background radiation in the light of observations of the diffuse microwave spectrum. The results have already led to one joint publication. Mr Rose has carried out the tasks entrusted to him with great care and expertise. He is a gifted scientist and capable of finding original solutions independently. He has taught himself electronic data processing and the numerical treatment of differential equations. His disposition allows him to fit well into the group. The delay in the doctoral proceedings (two years after completion of the work) is due in part to a certain indifference that has persisted despite efforts by the group.

Mr Rose speaks English as his mother tongue and has about the same command of German. His Russian needs improvement. He has yet to sit an examination in Russian.

\end{quote}

The ban on all collaboration also ruled out joint publications. Work ready for publication on spatially homogeneous, anisotropic cosmological models and on radiative transfer of the cosmic microwave background was simply left to lie. The collaboration with Zel’dovich’s group had ended before it had properly begun.

After the group was disbanded my colleagues remained in Ruben’s department without clearly defined research topics. Kim defended his thesis in June 1972 without me there \cite{ref2}. Ruben suggested that he turn it into a paper. Kim declined, ‘since work along these lines has appeared in the literature in the meantime and the topic is of no great importance’. Kim had a well-developed ability to assess his own scientific work and that of others critically. Ruben came from astronomy and had no idea about general relativity. He could give Kim no topics to work on.

By then the institute had increasingly come to resemble a feudal absolutist court. Treder’s rule was absolute and any doubt about his scientific pronouncements was out of the question. His vassals enjoyed a great deal of freedom in this habitat, where life could be comfortable.

For Kim Rose and his development as a scientist, the situation was disastrous. Even in my research group he had had difficulty with deadlines and attendance, which I had overlooked because of his excellent scientific work. As long as he was regarded as one of Treder’s vassals, he could carry on living as before, without specific tasks, for a long time.

Kim’s personal difficulties were also mounting. His marriage had failed. In May 1973 his partner took her own life as a result of mental illness. He himself was drinking heavily at the time.

From May 1974 he belonged to a new relativistic astrophysics group reporting to Hans Oleak, head of the Extragalactic Astronomy Division. By then Hans Oleak had come round to Treder’s line and in 1973 had written his habilitation thesis on ‘Trederian cosmology’. Kim had little interest in such topics.

To escape the tiresome commute, Kim had tried to find somewhere to live in Potsdam, but had succeeded only temporarily. As early as 1972 he had applied for a flat through the institute. Nothing came of it, but it prevented him from applying for a flat in Berlin.

In December 1975, when he was required to report on his work, he suffered what appeared to be an epileptic seizure during the talk. Neurological examinations at the Charité  , East Berlin’s best-known hospital, suggested that it had probably not been epilepsy. The cause of Kim’s collapse remained unclear. His heavy drinking, lack of sleep, irregular habits and the strain of working on subjects he considered pointless might together explain it.

In April 1976 yet another department was formed, headed by a pupil of Treder’s, and Kim joined it. A talk Kim gave on a subject he had worked on previously was judged unfavourably. The work was to be discontinued. Kim delayed reporting on another topic for some time so as to get the overall approach clear in his own mind. He was very restless, drank a great deal and suffered further seizures in July and October 1976. He rarely met the attendance requirement in Babelsberg.

The first disciplinary proceedings followed in November 1976. He was given a ‘severe reprimand’ and ordered to report to the institute every day. Kim tried it for a few days. It was clear, however, that he could not keep it up.

His former boss Gerhard Ruben had some understanding of Kim’s problems. Perhaps this was because their lives had followed similar paths. Both had grown up abroad and surely had difficulties at first in feeling at home in the GDR. Both had fathers who were professors, knew one another and worked in related fields. After the disciplinary proceedings Ruben went to see Kim at his flat in Berlin and tried to understand his worries and difficulties. Under the circumstances, however, they could not be resolved.

Shortly before Christmas 1976 Ruben announced a second disciplinary hearing. Kim had failed to comply with the requirements imposed on him. Treder had given an unfavourable assessment of one of Kim’s work reports. This time the proceedings were conducted by D.-E. L., alias IM ‘Walter’, rather than by Ruben. His verdict was that Kim should be dismissed without notice.

Many who are nostalgic for the GDR today believe that its workers were protected against dismissal by the Labour Code. In fact there was a tried and tested way of getting rid of people who were out of favour. A series of disciplinary proceedings would be staged, each imposing conditions that could scarcely be met. Failure to comply would then trigger the next proceedings. The last would end with a dismissal without notice. I knew this method from personal experience, except that in 1973 the institute’s trade union had still been able to prevent my dismissal. One can gauge how harshly Kim was treated from the fact that he was ordered to repay his salary for every day he had been away from the institute.

\section{No Hope Left}

It was on 5 March 1977 that a telephone call startled and infuriated me. Kim’s mother, Edith Rose, rang me at home to say that the institute had dismissed him without notice on the grounds that his work was inadequate.

The letter of dismissal was dated 5 January 1977. Kim Rose had appealed to the institute’s trade-union disputes committee, but it had already ruled against him. At the final hearing on 16 February all the members of the committee voted against Kim Rose except Helmut Domke, who abstained. His last recourse was to bring an action against the institute before the competent labour court. The hearing would not take place until September.

Kim had been through all this by the time his mother rang.

It is hard to believe that I had heard nothing whatever about these events. My day at the institute was different from Kim’s, so I had scarcely seen him in recent years. I remember a conversation with one of Kim’s colleagues on the way to Babelsberg Observatory, some time around November 1976. When I asked what Kim Rose was doing, his curt reply was, ‘We’ve heard nothing from him.’

From the second half of 1976, meetings of Ruben’s department, to which I still belonged, were increasingly held without me. That did not bother me, as I already had my hands full. Together with the director of Tautenburg Observatory, Professor Nikolaus Richter, I was analysing his galaxy counts in four fields around the globular cluster M3. Every day I sat in the computing centre on the Academy’s site in Adlershof. Working on its Soviet-built BESM-6 computer was a little easier than on the Elliott in Dresden, since we used labelled punched cards for input instead of punched tape. Testing programs, however, was still time-consuming. It took two or three hours for a test job to come back. In the meantime I worked on the models of the galaxy distribution.

My contact with the institute dwindled to telegrams and telephone calls inviting me to meetings and then withdrawing the invitations. To this day I cannot fathom what made Ruben manoeuvre in this way. Kim’s dismissal suggested there might be a connection. Had I known in time about the measures taken against Kim Rose, I would have taken his side for obvious reasons, both as a colleague and personally. Was Ruben trying to prevent me from intervening, or did he perhaps hope I would help Kim stay at the institute?

On 5 May 1977 I wrote to Ruben to protest against this practice of keeping me misinformed:

\begin{quote}

For years it was customary to let me know the dates of Division II meetings in a brief telephone call, and the arrangement worked smoothly. Last year you decided that invitations should be sent in writing instead. The resulting delays meant, for example, that I was unable to attend the meeting on 17 September 1976 because the written notice reached me too late. After 17 September I was not told about any further meetings. Only on 25 January 1977 did you tell me verbally and by telegram that a departmental meeting was scheduled for 27 January at 13.30. On 26 January, after office hours, Dr Gußmann telephoned to say that the meeting would be postponed to a later date yet to be fixed. According to a written notice, the next departmental meeting was to be held at 11.00 on 17 February. It was brought forward to 9.00 at short notice, without my being told in time. When I raised this on 17 March, you told me that I could not expect to be informed in writing or verbally of the dates of departmental meetings and would have to ask about them myself. In the following weeks I repeatedly asked Dr Gußmann about departmental events without getting a clear answer.

Other incidents are equally hard to understand. On 30 November 1976 the Scientific Secretariat informed me that you wished to speak to me on the morning of Monday, 6 December. At about 21.00 on Sunday, 5 December, you telephoned me at home to say, without giving a reason, that you no longer wished to have the discussion.

The incidents described point to serious shortcomings in the management of the department. I have the impression that there was a deliberate intention to keep me misinformed.

\end{quote}

As soon as his mother rang I tried to reach Kim, but he was out. Kim had many friends among his fellow students. One was the biophysicist John Erpenbeck, whose parents were also prominent figures in the GDR. I went to see Jonny at his flat on 12 March to ask him to help his friend. At an internal institute meeting in October 1971, Jonny had been there when Kim failed to turn up for the talk he was due to give. He knew how careless Kim could be. Now he advised me against doing anything. Kim had lived life to the full as few others had. I suggested exploring the possibility of finding Kim Rose a position in Cambridge, England. ‘I hope I’m still sufficiently well known there to make it possible.’ Jonny replied, ‘Make sure the Stasi don’t find out.’

It was only on 22 March that I reached Kim. He told me in detail how he had been harassed. He had been accused of rarely turning up at the institute and of producing inadequate scientific work, and had been ordered to spend a full eight working hours there every day. It vividly reminded me of similar measures taken against me in the past. On top of those eight hours were another five or so hours’ travel each day from Berlin-Weißensee to Potsdam-Babelsberg and back via the outer suburban railway ring. Kim could not keep that up, especially in winter.

While he was at the institute Kim had been forbidden to work with me. Now that he had been dismissed without notice, we thought the ban could no longer apply. We agreed to meet regularly in the Berlin State Library, initially to prepare our earlier work on the polarisation of the background radiation for publication. We did so very quickly. Five years had gone by, but the work was still topical. This did not suit the institute’s bureaucrats at all. This time Ruben forbade me to work with Kim ‘on institute topics’ and questioned Kim’s authorship of the paper we had submitted. To make publication possible, I sent Ruben a second letter on 5 May 1977:

\begin{quote}

On 25 April you asked me to state in writing what share the two authors, G. Dautcourt and Kim Rose, had in the results of the paper ‘Polarized Radiation in Relativistic Cosmology’, submitted to the Scientific Secretariat on 11 April. The paper is based primarily on work undertaken jointly in 1970–71. The authors’ contributions to the individual results cannot be clearly disentangled. It can be said, however, that the representation of the spin functions by products of direction vectors, the representation of the scattering matrix by these polynomials and, in that connection, the expansion of the right-hand side of the transfer equation are due to Dr Rose. I formulated and expanded the left-hand side. The results obtained in 1970–71 are outlined in the research group’s annual report for 1971. The group was disbanded at short notice in November 1971, after which its members, including Dr Rose, were forbidden to work with me. It was therefore impossible to pursue this work further. The inclusion of the topic ‘Propagation of Radiation Fields in Cosmological Models Taking Account of Electron Scattering and the Presence of Magnetic Fields. Determination of the Expected Anisotropy and Polarisation Properties of the 3 K Radiation’ in the Central Institute for Astrophysics’ 1977 plan made it necessary to return to the earlier results and present them in full in the enclosed manuscript.

\end{quote}

After the paper had been ‘defended’ before Ruben’s group, it could be published \cite{ref3}. Kim and I also considered the prospects of reviving our old work on spatially homogeneous, anisotropic cosmological models. So many papers had appeared in the intervening years, however, that our contribution would no longer have been topical. A great deal of work still had to go into it.

Kim Rose’s parents had consulted Ziemann, a legal expert who lived in their block of flats in Schulze-Boysen-Straße in East Berlin, and who was to represent Kim before the labour court.

In that capacity he came to my flat with Kim’s father, Fred Rose, to discuss how to proceed. He had represented other people in labour disputes with the Academy of Sciences. In all probability he, too, was an ‘unofficial collaborator’ of State Security. In the circumstances this need not have been a disadvantage. He later withdrew from the case. Ziemann disagreed with the purely defensive argument Kim wanted to make, namely that alcoholism was an illness, in order to secure his reinstatement. Another acquaintance of Fred’s then represented Kim.

The hearing was set for 20 September 1977. On 14 September I had an accident. I fell while running cross-country and was unable to attend the hearing. Kim lost the case.

Over the following months Kim seemed to lose interest in working with me. He hinted at other possibilities without going into detail. He stopped coming to our regular meetings at the library.

I never saw him again. Kim struggled to keep himself afloat by doing translation work. He kept his interest in physics. I heard he wanted to attend the 1980 gravitation conference in Jena, but he did not manage to go. Even in the last year of his life he was still trying to get a computer with his father’s financial help. His health went steadily downhill. He did not seek treatment and did not give up his way of life. The whole of his later life was ‘an inexorable slide into wretchedness’, as Monteath and Munt write \cite{ref1}. They describe how Kim’s mother found him dead on 18 June 1989. He died utterly alone, at the age of only forty-eight. The diagnosed cause of death was oesophageal cancer with lung metastases.

A life had ended that could have turned out quite differently.

\section*{Acknowledgements}

I would like to thank Dr Ruth Struwe and Dr Reinhard Buthmann most warmly for reading the article and for their valuable suggestions. I would also like to extend my heartfelt thanks to Kathrin Starkloff for the portrait and for sharing her thoughts on her father, Kim Rose.


\begin{thebibliography}{8}

\bibitem{ref1} Peter Monteath and Valerie Munt, \textit{Red Professor: The Cold War Life of Fred} \textit{Rose}, Wakefield Press, 2015.

\bibitem{ref2} K. Rose, \textit{Über den Einfluss irreversibler Vorgänge in einem gravitierenden Gas} [On the Influence of Irreversible Processes in a Gravitating Gas], doctoral thesis, Academy of Sciences, Berlin, 1972.

\bibitem{ref3} G. Dautcourt and K. Rose, ‘Polarized Radiation in Relativistic Cosmology’, \textit{Astron. Nachr.} 299 (1), 13–23, 1978.

\bibitem{ref4} Reinhard Buthmann, \textit{Versagtes Vertrauen. Wissenschaftler der DDR im Visier} \textit{der Staatssicherheit}, Göttingen, 2020.

\bibitem{ref5} Günther Rüdiger, \textit{The Astrophysical Observatory Potsdam – Triumph and} \textit{Tragedies – 1874–1991}, Springer Nature, Astronomers’ Universe, 2026.

\bibitem{ref6} Klaus Fritze, \textit{Meine Jahre auf der Babelsberger Sternwarte}, Romantruhe (production and publication), Kerpen, 2017.

\bibitem{ref7} BArch, MfS AIM 2470/87, p.48

\bibitem{ref8} Roberto Lalli, \textit{Building the General Relativity and Gravitation Community Dur}\textit{ing the Cold War}, SpringerBriefs in History of Science and Technology, 2017.

\bibitem{ref9} Reinhard Buthmann, ‘Ein gerader Weg: Georg Dautcourt’, in \textit{Astronomie in der} \textit{DDR}, ed. W. R. Dick and P. Ackermann, Akademische Verlagsanstalt, 2025.

\end{thebibliography}
\end{document}